\documentclass[10pt,conference,a4paper,twocolumn]{IEEEtran}
\IEEEoverridecommandlockouts
\usepackage[marginparwidth=0pt,left=15mm,right=13mm,top=19mm,bottom=43mm,columnsep=6.3mm]{geometry}
\usepackage{cite}
\usepackage{amsmath}
\usepackage{graphicx}
\usepackage{url}
\usepackage[acronym]{glossaries}
\usepackage{paper_acronyms}
\usepackage{orcidlink}
\usepackage{tikz}
\hypersetup{hidelinks}
\usepackage{pgfplots}
\pgfplotsset{compat=1.18}
\newcommand{\wlrare}{\textnormal{\textsc{Rare-State}}}
\newcommand{\wlperiodic}{\textnormal{\textsc{Periodic}}}
\newcommand{\wltimerq}{\textnormal{\textsc{Timer-Queue}}}
\newcommand{\pvanilla}{\textnormal{\textsc{Vanilla}}}
\newcommand{\pfull}{\textnormal{\textsc{Full}}}
\begin{document}
\title{
    Selectable In-Pointer ECC Hardening for FreeRTOS
    \thanks{
		This work was carried out within the Space It Up project funded by the Italian Space Agency, ASI, and the Ministry of University and Research, MUR, under contract n. 2024-5-E.0 - CUP n. I53D24000060005.
	}
}
\author{
    \IEEEauthorblockN{
        Luca Mannella \orcidlink{0000-0001-5738-9094},
        Stefano Di Carlo \orcidlink{0000-0002-7512-5356},
        Alessandro Savino \orcidlink{0000-0003-0529-7950}
    }
    \IEEEauthorblockA{
        \textit{Department of Control and Computer Engineering, Politecnico di Torino}\\
        Turin, Italy\\
        \{luca.mannella, stefano.dicarlo, alessandro.savino\}@polito.it
    }
}
\maketitle
\thispagestyle{empty}
\bstctlcite{EAcontrol}

\begin{abstract}
\glspl{rtos} play a crucial role in safety-critical domains.
The corruption of a kernel pointer can compromise scheduling and system availability, leading to critical failures.
To enhance their reliability, this work presents a software hardening mechanism that encodes a 48-bit pointer payload within its original 64-bit storage word using a single-error-correcting Hamming code.
The implemented solution also allows selecting at build time the target pointers to protect, without enlarging kernel objects or replicating execution.
To demonstrate the efficacy of our proposed approach, we conducted a campaign of 293,040 transient and permanent fault injections targeting 10 kernel pointer locations.
We observed that the non-Benign outcome rate decreases from 90.35\% without protection to 0.39\% with all targets protected.
Additionally, fault-free measurements characterize the timing overhead, while static analysis shows a code size increase of less than 1.8\%.
\end{abstract}
\glsresetall


\section{Introduction}

\glspl{rtos} provide the scheduling and resource-management services on which many embedded applications depend.
The corruption of persistent kernel state can compromise the entire system, even when application data are intact.
Radiation and \gls{fi} studies highlight the relevance of \gls{os} dependability~\cite{De-Sio:2023aa, Gobatto2024TDMR}. In particular, our previous work on FreeRTOS shows that some kernel pointers can be highly sensitive to faults~\cite{Mannella2026KRONOS}. However, their vulnerability may depend on the workload and execution paths, suggesting that protection should be applied selectively.

To mitigate this issue, many software-based fault-tolerance techniques have been proposed, operating at different abstraction levels, from instruction-level redundancy~\cite{Reis2005SWIFT} to application-level error detection~\cite{Esposito2026TDMR}.
Among these techniques, selective hardening typically aims to balance protection effectiveness and implementation costs~\cite{Polian2011Selective}.
Existing kernel hardening techniques include data structures protected by \glspl{ecc}~\cite{Borchert2013DSN, Borchert2017TDSC}, microkernel instrumentation~\cite{Borchert2015PLOS} and dependable \gls{rtos} designs~\cite{Hoffmann2015dOSEK, Santini2017RTOS}.
Pointer protection has also been explored through error detection~\cite{Schilling2018Pointers}, in-pointer error correction~\cite{Levy2019PointerECC} and hardware-assisted return-address authentication~\cite{Wang2022RetTag}.

Building on these approaches, this work addresses the combined need for (i) corrective pointer protection, (ii) fine-grained selectivity and (iii) limited resource overhead in \glspl{rtos}.
Indeed, we propose a software mechanism that stores a shortened Hamming codeword~\cite{Hamming1950} within the original pointer word (i.e., without additional per-pointer storage or dedicated hardware).
The implemented \gls{poc} also allows protection to be enabled independently at compile time for different FreeRTOS kernel pointers, enabling incremental hardening based on their experimentally assessed vulnerability.
Experimental results demonstrate the progressive improvement in system resilience and characterize the associated execution-time and memory costs.

\section{Proposed Approach}

\subsection{In-place pointer protection}

\begin{figure}[ht]
    \centering
    \includegraphics[width=\linewidth]{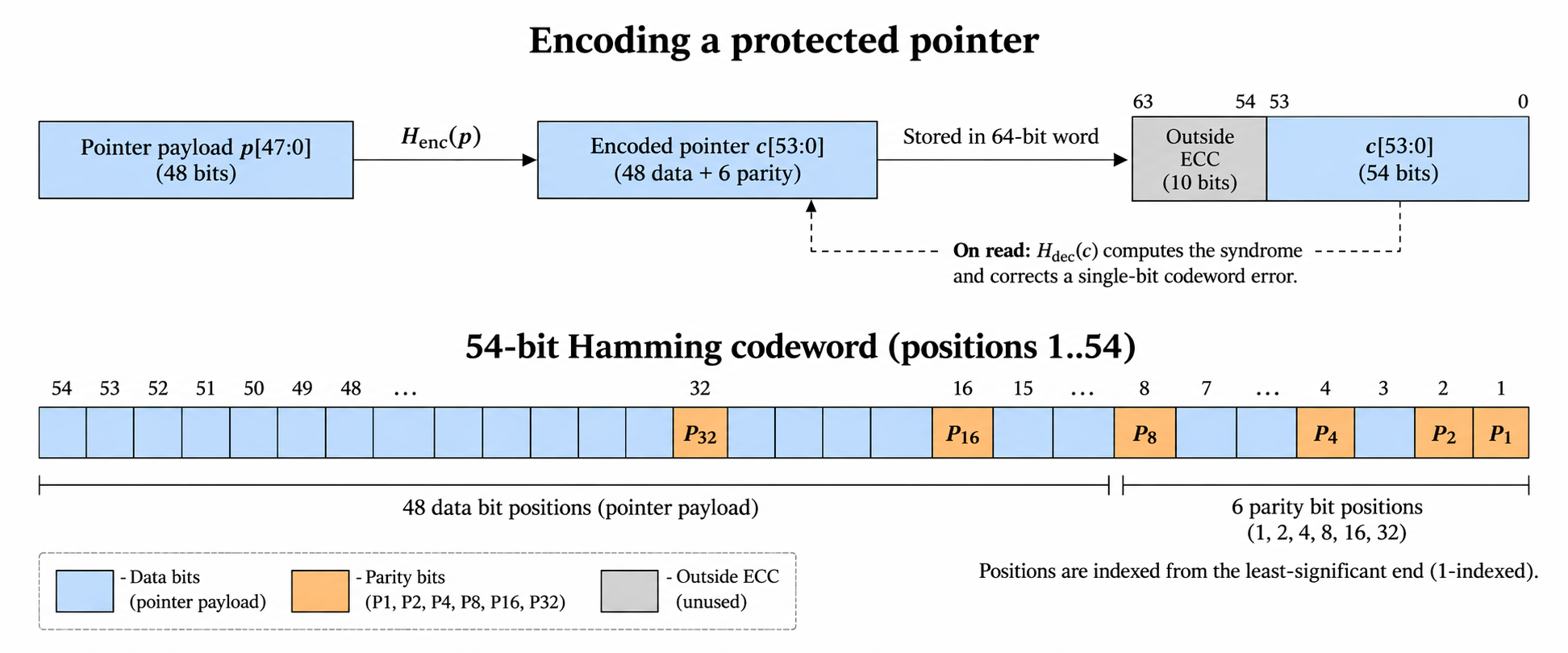}
    \caption{Proposed pointer encoding and Hamming \glsentryshort{sec} layout within a 64-bit storage word. Parity positions are interleaved with the payload.}
    \label{fig:encoding}
\end{figure}

Our \gls{poc} targets 64-bit environments in which protected pointer values can be represented by their lower 48 bits. It applies a shortened Hamming \gls{sec} code~\cite{Hamming1950}, placing 48 data bits and six parity bits in the original pointer word (Fig.~\ref{fig:encoding}). The remaining ten bits are unused. The parity bits occupy positions 1, 2, 4, 8, 16, and 32 (one-indexed from the \gls{lsb}), so that the syndrome identifies the position of a single corrupted codeword bit.

The decoder corrects this bit and extracts the original pointer payload before use.
The encoder and decoder were implemented using standard integer and bitwise operations on fixed-size codewords, without dynamic allocation or custom processor support. The implementation uses bounded loops; its execution time may depend on the input and syndrome. The \gls{ecc} has been compiled for RV64 without requiring the Zbb extension.
The protection corrects single-bit errors within the stored codeword before the pointer is used. It does not cover unrelated kernel data, multiple erroneous bits in the same codeword, or corruption of the decoded pointer in registers or on the stack.

\subsection{Selectable kernel integration}

The FreeRTOS integration wraps selected pointer writes and reads with target-specific encoder and decoder macros. If protection is turned off for a target, its macros pass the value unchanged. If enabled, the pointer is stored in encoded form and decoded before dereferencing or use. No additional pointer field or shadow storage is required.
The protection mechanism introduces no additional synchronization primitives, although encoding and decoding may increase the duration of existing critical sections.

Specifically, ten targets were considered:
\textit{pxCurrentTCB}, \textit{pxDelayedTaskList}, \textit{pxOverflowDelayedTaskList}, \textit{pxCurrentTimerList}, \textit{pxOverflowTimerList}, \textit{xTimerQueue}, \textit{xIdleTaskHandle}, and three fields of the current \gls{tcb} (\textit{pxTopOfStack}, \textit{pxStack}, and \textit{pxTaskTag}).
Their vulnerability depends on how frequently and under which conditions they are accessed during workload execution. We therefore separate the protection mechanism from the selection policy.

The policy ranks targets by the fraction of non-Benign outcomes observed in unprotected \gls{fi} runs before measuring any protected profile.
A profile $P_k$ protects the first $k$ targets of this fixed ranking, with $P_0$ denoting \pvanilla{} and $P_{10}$ denoting \pfull{}. Intermediate profiles enable one additional target at a time, without changing the workload. This procedure evaluates incremental protection without establishing that the ordering minimizes execution-time cost.

\section{Experimental Evaluation}

\subsection{Fault-injection methodology}

Experiments use the FreeRTOS POSIX port with fixed-priority preemptive scheduling and a 100-kHz tick rate. Three workloads based on TACLeBench kernels~\cite{TACLeBench} exercise complementary kernel paths. \wlperiodic{} runs SHA, FFT, and CUBIC as periodic tasks, while \wltimerq{} uses a software timer and a queue to activate a CUBIC worker. \wlrare{} deliberately exercises all ten target locations, including rarely accessed stack, tag, and overflow-list state, as well as a tick-counter wraparound. We use \wlrare{} for the incremental resilience study and the other workloads for representative fault-free timing measurements.

Using KRONOS~\cite{Mannella2026KRONOS}, we inject one fault per execution: a transient bit flip or a permanent stuck-at-complement fault. \Gls{pe} injections address the same logical payload bits in raw and encoded pointers; \gls{fw} injections sample the entire 64-bit word, including parity and unused positions in encoded pointers. Each profile uses 666 injections per target and fault population (\gls{pe}/\gls{fw}, transient/permanent), following statistical \gls{fi} sampling~\cite{Leveugle2009FI}.
The resulting 26,640 injections per profile give 293,040 injections across the eleven profiles.
The unprotected baseline ($P_0$) is evaluated using a separate \gls{fi} campaign from that used to establish the vulnerability ranking.

Outcomes are Benign when the execution completes correctly without a classified delay; the other categories are \gls{sdc}, DELAY, combined \gls{sdc} and DELAY, HANG, and CRASH. A DELAY flag is set at a nominal 5\% increase over each profile's fault-free elapsed-tick reference; this is not an application deadline test.

\subsection{Resilience and protection cost}

\begin{figure}[!ht]
\centering
\begin{tikzpicture}
\begin{axis}[
    name=mainplot,
    width=\columnwidth,
    height=0.65\columnwidth,
    xmin=-0.15,xmax=10.15,
    ymin=0,ymax=100,
    xtick={0,1,2,3,4,5,6,7,8,9,10},
    xticklabels={V,1,2,3,4,5,6,7,8,9,F},
    ytick={0,20,40,60,80,100},
    xlabel={Protection profile},
    ylabel={Non-Benign rate (\%)},
    tick label style={font=\scriptsize},
    label style={font=\scriptsize},
    every axis plot/.append style={semithick,mark=*,mark size=1.4pt},
    clip=false,
    grid=major,
    major grid style={draw=gray!15, line width=0.2pt},
]
\addplot coordinates {(0,90.35) (1,80.32) (2,70.37) (3,60.14) (4,50.28) (5,40.85) (6,31.08) (7,21.49) (8,11.63) (9,2.47) (10,0.39)};
\draw[densely dashed] (axis cs:8,0) rectangle (axis cs:10.12,12);
\end{axis}
\begin{axis}[
    at={(mainplot.north east)},
    anchor=north east,
    xshift=-7pt,yshift=-7pt,
    width=0.43\columnwidth,
    height=0.34\columnwidth,
    xmin=7.8,xmax=10.2,
    ymin=0,ymax=12,
    xtick={8,9,10},
    xticklabels={$P_8$,$P_9$,\textsc{Full}},
    ytick={0,3,6,9,12},
    tick label style={font=\scriptsize},
    every axis plot/.append style={semithick,mark=*,mark size=1.3pt},
    axis background/.style={fill=white},
    clip=false,
    ymajorgrids=true,
    xmajorgrids=false,
    major grid style={draw=gray!15, line width=0.1pt},
]
\addplot coordinates {(8,11.63) (9,2.47) (10,0.39)};
\node[anchor=south east,font=\scriptsize,inner sep=1.5pt] at (axis cs:9.5,3.0) {2.47};
\node[anchor=south east,font=\scriptsize,inner sep=1.5pt] at (axis cs:10.23,0.8) {0.39};
\end{axis}
\end{tikzpicture}
\caption{Aggregate non-Benign rate on \wlrare{} (26,640 injections per profile). The inset magnifies the final three profiles.}
\label{fig:resilience}
\end{figure}
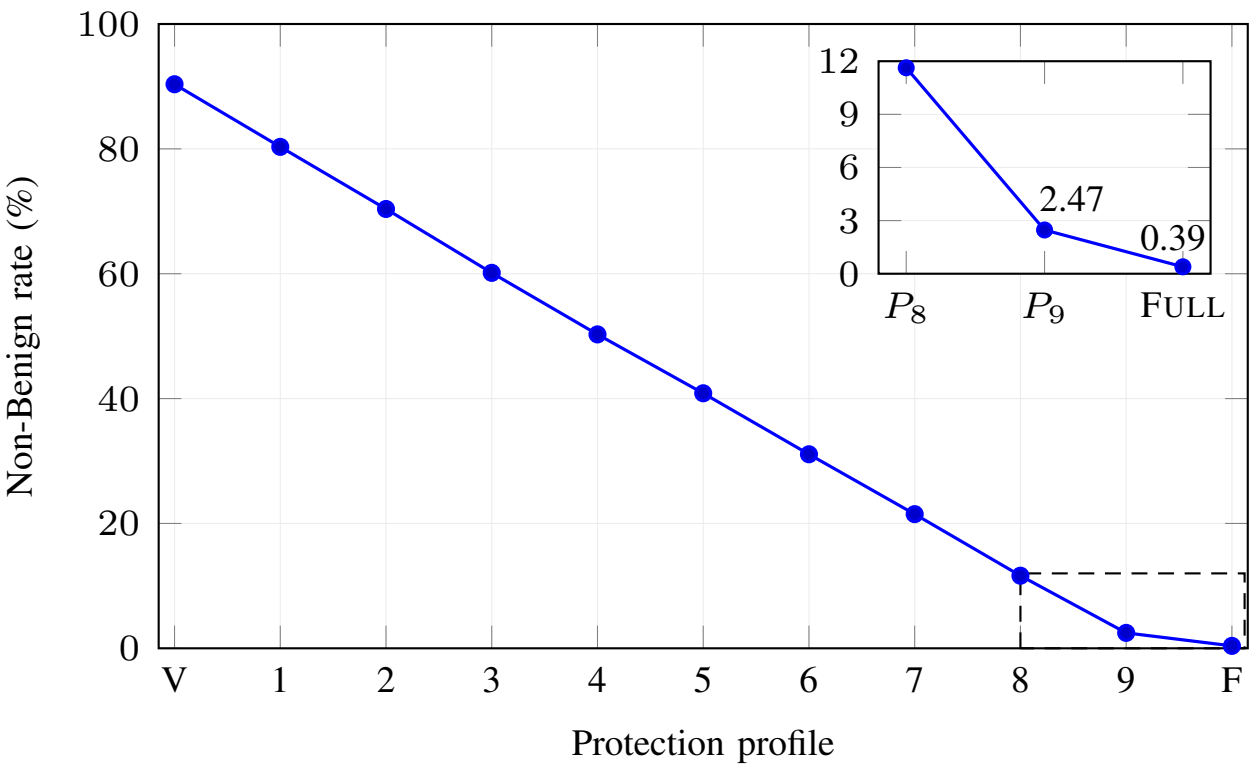

Figure~\ref{fig:resilience} shows a monotonic decrease in the aggregate non-Benign rate, from 90.35\% in \pvanilla{} to 2.47\% at $P_9$ and 0.39\% in \pfull{}, a 99.57\% relative reduction. The last step reduces the remaining non-Benign rate by 84.2\%. The \gls{pe} and \gls{fw} populations show the same decreasing trend for transient and permanent faults under the evaluated fault model.

The timing overhead introduced by our \gls{poc} was assessed on the POSIX port through 100 fault-free executions for each combination of workload (\wlperiodic{} and \wltimerq{}) and protection profile (\pvanilla{} and \pfull{}), for a total of 400 executions.
Compared with \pvanilla{}, \pfull{} increases the median steady-state task \gls{cpu} time by 6.89\% in \wlperiodic{} and the median callback-to-completion
latency by 11.77\% in \wltimerq{}.
These measurements characterize the observed timing overhead without establishing \gls{wcet} bounds or schedulability guarantees.
Regarding the memory overhead, \pfull{} increases the executable code size by 1008--1012~B (1.55--1.72\% across the three workloads), with no measured increase in the \texttt{.data} or \texttt{.bss} sections.

\section{Conclusion}

Our proposed approach enables progressive improvements in resilience without additional per-pointer storage, allowing the protection scope to be tailored to the workload and its timing requirements.
The results show that it substantially reduces observable failures under single-bit fault injection.

\section*{Acknowledgment}
{\small
The authors thank Dimitri Schiavone for his contributions to this research during his master's thesis.\par}

\IEEEtriggeratref{9}
\bibliographystyle{IEEEtran}
\bibliography{extended_abstract_references}
\end{document}